\documentclass[conference]{IEEEtran}
\usepackage{cite}
\usepackage{amsmath,amssymb}
\usepackage{graphicx}
\usepackage{booktabs}
\usepackage{url}
\usepackage[hidelinks]{hyperref}

\begin{document}

\title{Visualizing Continuous Scalar Fields on\\Walkable Street Networks:\\Centralities and Exact Walking-Time Profiles}

\author{
\authorblockN{Simonee Ezekiel M. Mariquit and Jaderick P. Pabico}
\authorblockA{Institute of Computer Science\\
University of the Philippines Los Ba\~{n}os\\
College 4031, Laguna, Philippines\\
smmariquit@up.edu.ph, jppabico@up.edu.ph}
}

\maketitle

\begin{abstract}
Visualizing network measures on street maps presents two related challenges: representing values continuously along road geometries and accurately depicting quantities that vary within road segments. We present a lightweight Python-based pipeline using OSMnx, NetworkX, and Matplotlib for visualizing scalar fields on walkable street networks. The approach supports three representations: flat coloring for edge-defined measures, adaptive polyline subdivision with midpoint coloring for interpolated node-defined measures, and exact piecewise-linear profiles for walking time along road segments. For node-defined measures, interpolation is performed along the actual polyline geometry, with subdivision determined by the difference between endpoint color values. For walking time, the formulation accounts for travel from either endpoint and explicitly splits bidirectional segments at interior points where the shortest travel-time paths meet. We evaluate the pipeline on the walkable street network of the University of the Philippines Los Ba\~{n}os, comprising 1,014 nodes, 1,468 edges, and 49.2 km of road segments. Compared with fixed 1.5 m subdivision, adaptive subdivision reduces the number of rendered line pieces by 39\%–74\%, depending on the visualized measure. For a main-gate origin, straight-line interpolation underestimates the exact walking time at interior segment locations on 455 segments, with a mean maximum underestimation of 0.14 minutes per segment and a maximum of 2.1 minutes. Building the rendering collections takes 0.02–0.45 seconds in the evaluated configurations. The results demonstrate a computationally lightweight approach to rendering centrality and walking-time fields on geospatial networks while preserving the distinction between node-defined, edge-defined, and continuous spatial quantities.


\end{abstract}


\section{Introduction}

Road networks can be represented as spatial graphs whose nodes correspond to intersections and dead ends, and whose edges represent the road segments connecting them.
Graph-theoretic measures such as betweenness and closeness centrality characterize the structural importance of network elements and are widely used in the analysis of urban street systems~\cite{freeman1977,crucitti2006,porta2006}.
Visualizing these measures on geographic maps, however, requires more than assigning colors to graph elements: the representation must communicate both the underlying network structure and the spatial distribution of the associated values.
This is a recognized challenge in geospatial network visualization, where geographic and topological information must be integrated without compromising visual readability~\cite{schottler2021}.

A common approach is to assign a single color to each road segment or to color only the intersections.
Although these representations preserve the distinction between edge-defined and node-defined quantities, they can introduce visual discontinuities or leave portions of the road geometry without an explicit representation of the associated values. In particular, flat edge coloring can produce abrupt color transitions at intersections, making it more difficult to visually trace corridors across adjoining segments. 
Interpolating node values along the geometric paths of their connecting edges offers an alternative representation, but it is a visualization choice rather than a new definition of the underlying network measure. 
Consequently, the resulting gradients must be interpreted as transitions between node values, not necessarily as measurements of the physical conditions along the road.

A related problem arises when visualizing accessibility and travel time. Unlike centrality measures defined on graph nodes or edges, shortest-path travel time from an origin can be defined at every point along a network segment. 
Network-based accessibility mapping and network-focused isochrones have demonstrated the value of representing travel-time information directly on transportation network geometries rather than relying exclusively on interpolated geographic areas~\cite{okabe2008,allen2018}.
However, assigning travel times only at segment endpoints and linearly interpolating between them may not reproduce the actual shortest-path travel-time profile within a segment. 
When a segment can be approached from either endpoint, the minimum of the two possible travel times can produce an interior maximum.
An accurate visualization must therefore account for this piecewise-linear behavior and its interior breakpoints.

This paper presents a lightweight Python-based pipeline for visualizing centrality measures and walking-time fields on spatially embedded street networks. 
Using OSMnx, NetworkX, and Matplotlib, the pipeline supports three representations:
\begin{enumerate}
\item flat coloring of edge-defined measures; 
\item adaptive polyline subdivision and midpoint coloring for interpolated node-defined measures; and 
\item exact piecewise-linear walking-time profiles, including the subdivision of segments at interior travel-time maxima.
\end{enumerate}
The adaptive subdivision procedure uses the difference between endpoint color values to determine the required number of line pieces, avoiding unnecessary geometric subdivision when the corresponding color variation is small.

We evaluate the approach using the walkable street network of the University of the Philippines Los Ba\~{n}os (UPLB). The evaluation examines rendering-piece counts, construction times, color discontinuities, and the difference between exact and linearly interpolated walking-time profiles. The resulting implementation provides a computationally lightweight approach for mapping graph-based and continuous spatial quantities while retaining their distinct mathematical interpretations.




\section{Related Work}

\subsection{Centrality Measures and Spatial Network Analysis}
Graph centrality measures provide a basis for characterizing the structural importance of nodes and edges. Sadibuss~\cite{sabiduss1966} established an early graph-theoretic treatment of node centrality based on distances to other vertices, while Freeman~\cite{freeman1977} formalized betweenness centrality in terms of the extent to which a vertex lies on shortest paths between other vertices. Subsequent work developed efficient algorithms ($\mathcal{O}(nm + n^2 \log n)$) and variants for computing betweenness centrality~\cite{brandes2001,brandes2008}. Researchers have applied these measures to spatial networks, particularly urban street systems, where network structure and geographic configuration jointly influence the interpretation of centrality~\cite{crucitti2006,porta2006,barthelemy2011,kirkley2018}. These studies establish the analytical relevance of node- and edge-based centralities in street networks. Our work builds on these established measures and focuses instead on how their values can be represented along the geographic geometries of network edges.

\subsection{Geospatial Network Visualization}
Visualizing a network in geographic space requires the integration of its topological structure with its spatial representation. Sch\"otter et al.~\cite{schottler2021} surveyed geospatial network visualization and organized its design space around geographic representation, network representation, their visual integration, and user interaction. Their survey highlights the range of design choices involved in representing spatially embedded networks and the tradeoffs among readability, geographic context, and network structure. This perspective is relevant to our work because the visualization of centrality values is not simply a matter of assigning colors to graph elements: the representation must also account for the geometry of the underlying streets and the relationships among adjacent edges.

\subsection{Network Distance and Travel-Time Visualization}
Network-based spatial analysis distinguishes distances measured along a network from Euclidean distances measured directly in the plane. Okabe et al.~\cite{okabe2008}, for example, developed generalized network Voronoi diagrams using shortest-path distances and demonstrated their relevance to spatial partitioning and service-area analysis. Their work provides a foundation for representing spatial relationships in network space,  although its primary concern is the construction of network-based spatial regions rather than the continuous variation of travel time along individual edges.

Allen~\cite{allen2018} provides a closer visualization precedent by proposing network-focused isochrones, in which travel-time information is associated with network segments instead of being represented solely through accessible-area polygons. His approach assigns travel times to edges using endpoint values, including their average, and discusses the use of gradients as an alternative. In his examples, longer edges are subdivided and travel times are recomputed to reduce the generalization introduced by assigning a single value to an entire segment. Our approach extends this line of visualization by explicitly evaluating the minimum travel time to an arbitrary point along an edge from either endpoint. This formulation accounts for the possibility that the travel-time profile reaches a maximum within the edge rather than at either endpoint. It therefore provides a basis for representing the within-edge variation that a single edge value or a simple endpoint interpolation may not capture.

\subsection{Continuous Representation and Color Encoding}
Representing network attributes along geographic polylines requires choices about how values vary between graph elements and how those values are translated into visual marks. A constant edge value produces a uniform representation along the edge, whereas a node-defined value can be extended along incident edges through interpolation. In the latter case, the visual result depends on how the edge geometry is subdivided and how interpolated values are assigned to the resulting segments. Our implementation uses arc-length-based subdivision and midpoint sampling to approximate these continuous variations through individually colored line segments. Adaptive subdivision further reduces the number of rendered segments when the variation in the mapped values permits it.

Color encoding introduces a separate consideration. Crameri et al.~\cite{cramerri2020} emphasize that poorly designed color maps can distort the apparent variation in scientific data and can exclude readers with color-vision deficiencies. Accordingly, the choice and use of a sequential color map should be considered part of the visualization design rather than merely a software setting. Our implementation maps centrality values to percentile ranks before applying a sequential color map, allowing values with highly skewed distributions to occupy a broader portion of the color scale. This improves the visual differentiation of relative ranks but changes the interpretation of the colors: they represent relative positions within the observed distribution rather than directly comparable differences in raw centrality values.

Taken together, these studies establish the foundations for spatial network analysis, geographic network visualization, network-based travel-time representation, and scientific color encoding. Our contribution is not a new definition of centrality, a new network-distance measure, or a new general principle of color interpolation. Rather, we integrate and evaluate complementary rendering treatments for edge-defined measures, node-defined measures, and within-edge walking-time profiles in a geographic network. We also examine their rendering costs and the representational limitations of simpler alternatives.



\section{Methods}

\subsection{Network Representation and Preprocessing}\label{subsection:representation}

We represent the walkable street network as a spatial multigraph $G=(V,E)$, where $V$~denotes intersections and dead ends, and $E$~denotes the pedestrian-accessible paths connecting them. 
We obtained the walkable road network of the University of the Philippines Los Ba\~nos (UPLB) from OpenStreetMap using OSMnx~\cite{boeing2017}. During network acquisition, we called OSMnx's \texttt{graph\_from\_polygon()} method with \texttt{simplify=True} and \texttt{retain\_all=False}. The first parameter simplified the network topology by consolidating intermediate nodes along road segments, while the second retained only the largest connected component. We saved the resulting network as in a \texttt{GraphML} format, which served as the input to our visualization pipeline.

Our Python script loaded this prepared graph, identified the node nearest the selected origin, projected the network to UTM Zone 51N (EPSG:32651), and converted it to an undirected multigraph. The conversion allowed us to model pedestrian travel in both directions while retaining distinct parallel edges where present. Thus, the network used in our experiments was already simplified and restricted to its largest connected component before the visualization script processed it.


For each edge $e=(u,v)$, we retain its polyline geometry $\gamma_e$. We orient the coordinate sequence consistently from~$u$ to~$v$, reversing it when its first coordinate is closer to~$v$ than to~$u$. We parameterize positions along the resulting polyline by cumulative arc length $x\in[0,L_e]$, where~$L_e$ is the length calculated from its projected coordinates. When an edge has no stored polyline geometry, we use the straight line connecting its endpoint coordinates. We omit zero-length edges from the rendering procedures.


\subsection{Centralities and Normalization}\label{subsection:centralities}

We compute node betweenness centrality, node closeness centrality, and edge betweenness centrality using NetworkX~\cite{hagberg2008}, with the edge attribute length as the distance weight. We interpret these measures on the undirected multigraph described in Section~\ref{subsection:representation}.

To obtain an edge-level closeness measure, we construct the line graph~$L(G)$, in which each node represents an edge of~$G$, and two nodes are adjacent when their corresponding edges share an endpoint in the original network. We assign the connection between two adjacent line-graph nodes a weight equal to the average of the lengths of their corresponding edges:
$$
  w(e,f)=\frac{\ell_e+\ell_f}{2}
$$
where $\ell_e$ and $\ell_f$ are the stored edge lengths. This weight represents the distance between the midpoints of two segments that meet at an intersection, under the approximation that travel between the midpoints passes through that intersection. We then compute node closeness centrality on $L(G)$ and interpret the resulting value at each line-graph node as the closeness of its corresponding edge in~$G$.

For the visualization of centrality measures, we map raw values to empirical percentile ranks. Let $c_1,\ldots,c_n$ be the computed values for the nodes or edges under consideration. We define the percentile mapping as
$$
  F_n(c)=\frac{1}{n}\sum_{i=1}^{n}\mathbf{1}(c_i\leq c),
$$
where $\mathbf{1}(\cdot)$ is the indicator function. Thus, tied observations receive the same percentile, equal to the proportion of observations whose values are less than or equal to the tied value. We use this mapping to transform centrality values into colormap coordinates in~$[0,1]$.

We use Matplotlib's \texttt{plasma} colormap, sampled over the interval $[0,0.9]$ and represented by 256 entries. We exclude the palest portion of the colormap because it has poor contrast against the white map background. For walking time, we retain a linear scale in minutes and normalize values by the maximum shortest-path time among the network nodes. The walking time~$t(v)$ from an origin~$o$ is the shortest-path length divided by a speed of 4.5~km/h. The speed was the gait speed obtained from the work of~\cite{fidel2021}, adjusting for distances beyond 5 km with a reduction of 1 km/h for each additional kilometer~\cite{camarri2006,pabico2024}.



\subsection{Visualization of Edge-Defined Measures}

An edge-defined measure, such as edge betweenness or edge closeness, is represented by assigning a single scalar value and corresponding color to each edge. We preserve the geometry of each edge and assign its value to every straight segment composing its polyline. This produces a flat color along the complete edge, including its bends.

t an intersection, incident edges can have different values and therefore meet with different colors. We quantify these color discontinuities using the absolute differences between the normalized colormap coordinates of every pair of incident edges. For a node~$v$, let $E(v)$ denote its incident edges and let $F_n(c_e)$ be the percentile coordinate of the value assigned to edge~$e$. We calculate the pooled mean seam magnitude as
$$
  S = \frac{256\displaystyle\sum_{v\in V}\sum_{\substack{e,f\in E(v)\\e<f}}\left|F_n(c_e)-F_n(c_f)\right|}{\displaystyle\sum_{v\in V}\binom{d(v)}{2}},
$$
where $d(v)$ is the number of incident edges at~$v$. The result is expressed in nominal colormap levels out of 256. Nodes with fewer than two incident edges contribute no edge pairs to this calculation.


\subsection{Interpolation of Node-Defined Measures and Adaptive Subdivision}

A node-defined measure, such as node betweenness or node closeness, is available only at network intersections. To visualize its variation along an edge, we linearly interpolate the raw endpoint values. For an edge $e=(u,v)$, the interpolated value at arc length~$x$ is
\begin{equation}
  c_e(x)=c(u)+\frac{x}{L_e}\left[c(v)-c(u)\right],\qquad 0\leq x\leq L_e.\label{eqn:1}
\end{equation}

We apply the empirical percentile mapping described in Section~\ref{subsection:representation} to the interpolated values when assigning colors. Consequently, the interpolation is linear in the raw centrality values, whereas the resulting color variation is generally nonlinear because the empirical percentile mapping is not necessarily linear.

Matplotlib's \texttt{LineCollection} assigns one color to each straight line segment rather than continuously interpolating colors along a polyline. We therefore approximate the interpolated field by subdividing each edge into pieces of equal arc length, preserving the original bends of its geometry, and assigning each piece the color corresponding to the interpolated value at its midpoint.

We adapt the number of pieces to the colormap variation between the endpoint values. Let
$$
 q_e=\left|F_n(c(u))-F_n(c(v))\right|
$$
be the absolute difference between their percentile coordinates. We use 256 as the number of nominal colormap levels and define the adaptive subdivision count as
\begin{equation}
  k_e=\max\left(1,\min\left(\left\lceil256q_e\right\rceil,\left\lceil\frac{L_e}{\delta}\right\rceil\right)\right),\label{eqn:subdivision}
\end{equation}
 where $\delta=1.5\text{ m}$. The first term inside the minimum specifies a color-based subdivision count, while the second caps that count at the number of pieces in the fixed-step reference subdivision. Thus, adaptive subdivision never produces more pieces than the corresponding fixed-step baseline for the same edge geometry. 

 The color-based count is motivated by the nominal difference between endpoint percentile coordinates. However, because we interpolate raw values and subsequently apply the empirical percentile mapping, the color variation along an edge need not be linear. Moreover, when the geometric cap reduces the color-based subdivision count, neighboring midpoint colors may differ by more than one nominal colormap level. The adaptive rule should therefore be understood as a practical rendering heuristic rather than a strict guarantee on the color difference between consecutive pieces.


\subsection{Exact Walking-Time Fields}

We compute the shortest-path distance from a designated origin to every network node using Dijkstra's algorithm, with the stored edge attribute length as the distance weight. We convert these distances to walking times using a constant walking speed of 4.5~km/h, or 75~m/min.

For an undirected edge $e=(u,v)$, we model the walking time at an interior point a distance~$x$ from~$u$ as the minimum of the travel times obtained by approaching the point through either endpoint:
\begin{equation}
  t_e(x)=\min\left(t(u)+\frac{x}{s}, \;t(v)+\frac{L_e-x}{s}\right),\qquad 0\leq x\leq L_e,\label{eqn:travelTime}
\end{equation}
where~$s$ is the walking speed and~$L_e$ is the geometric arc length of the edge. This model assumes that pedestrians can traverse each retained edge in either direction, that walking speed is constant, and that an interior point can be reached only through one of the edge's endpoints.

The two affine functions in Equation~\ref{eqn:travelTime} may intersect strictly inside an edge. This occurs when
$$
  |t(u)-t(v)| < \frac{L_e}{s}.
$$
When this condition holds, the walking-time field increases from both endpoints to an interior maximum at
\begin{equation}
  x^*=\frac{L_e}{2} + \frac{s[t(v)-t(u)]}{2}.
\end{equation}

We split the edge at this position and subdivide the two resulting portions independently using the adaptive rule in Equation~\ref{eqn:subdivision}, with the endpoint values of each portion determining its color-based subdivision count. If the two affine functions do not intersect strictly inside the edge, the walking-time field is linear over the entire edge and no interior peak is present.

For visualization, we normalize walking times by the maximum shortest-path time among the network nodes and apply the resulting linear scale in minutes to the subdivided pieces. We evaluate the difference between this exact field and a straight-line interpolation of the endpoint walking times to quantify the error introduced by the latter representation.


\section{Results}

\subsection{Network Characteristics and Computational Workload}

The resulting UPLB walkable network contains 1,014 nodes and 1,468 edges, representing approximately 49.2~km of walkable segments. The median edge length is 20~m, while the longest edge measures 437~m. Most nodes have degree three (643 nodes) or four (204 nodes), while 155 nodes are dead ends. These characteristics describe a predominantly interconnected campus network with a relatively small number of long segments.

We computed the centrality measures on this network using edge length as the distance weight. On the test machine, node betweenness computation took 4.7~s, while edge betweenness took 5.1~s. Node closeness required 1.9~s, and edge closeness, computed on the line graph, required 3.4~s. These measurements indicate the computational cost of obtaining the network attributes before their visual representation. The subsequent map-construction times are reported separately.

\subsection{Visualization of Edge- and Node-Defined Measures}

The edge betweenness map assigns one value and color to each edge. This representation preserves the edge-level definition of betweenness but produces visible color discontinuities where incident edges have different values. Across the network, the mean pairwise difference among incident edge colors was 62 levels on the 256-level color scale. This result quantifies the discontinuity introduced by representing each edge independently; it does not, by itself, measure the perceptual severity of the seams.

\begin{figure*}[hbtp] 
\centering
\includegraphics[width=0.85\textwidth]{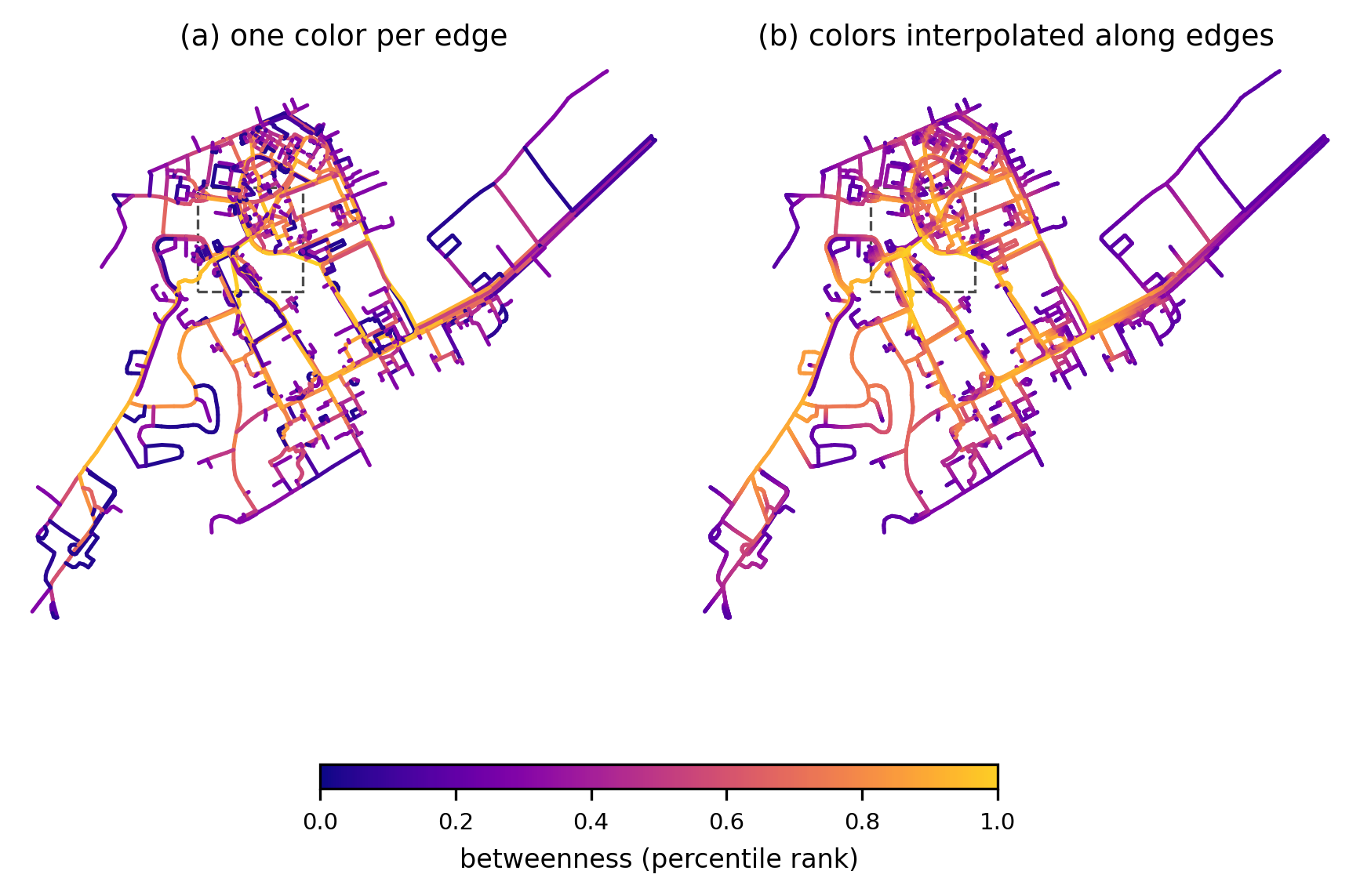}
\caption{Betweenness centrality on the UPLB walking network. (a)~Edge betweenness, represented by a uniform color along each edge. (b)~Node betweenness, interpolated between the endpoint nodes along each edge. The dashed box indicates the area enlarged in Fig.~\ref{fig:zoom}.}
\label{fig:btw}
\end{figure*}

\begin{figure*}[hbtp]
\centering
\includegraphics[width=0.85\textwidth]{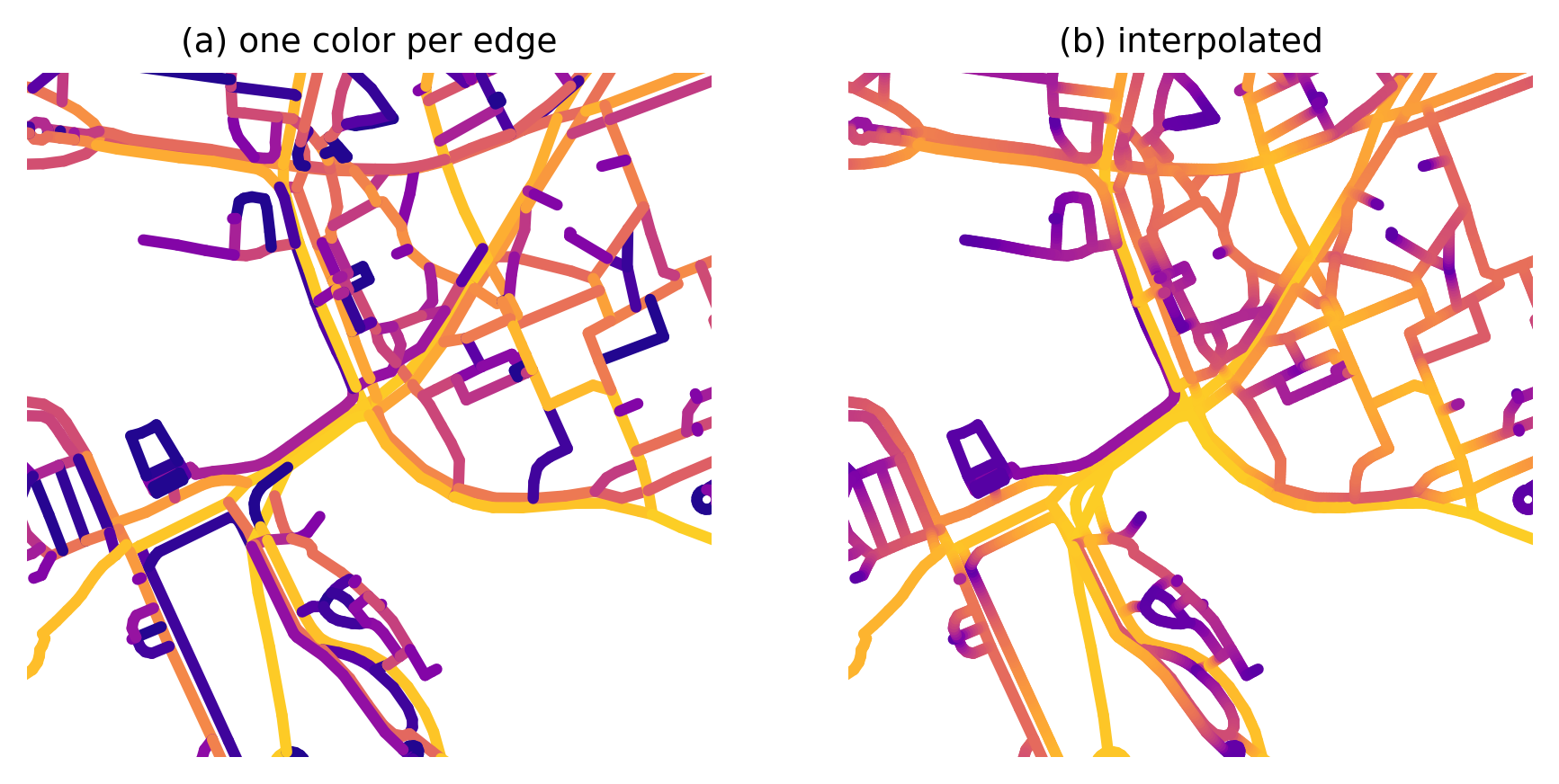}
\caption{Enlarged view of the area boxed in Fig.~\ref{fig:btw}, centered on the node with the highest betweenness centrality. (a)~Edge betweenness, showing color discontinuities between incident edges at intersections. (b)~Interpolated node betweenness, showing continuous color transitions across intersections.}
\label{fig:zoom}
\end{figure*}

Figure~\ref{fig:btw} presents the network-wide distributions of edge betweenness and interpolated node betweenness. Both representations highlight the main campus corridors, but the flat edge representation produces visible color discontinuities where incident edges have different values. Figure~\ref{fig:zoom} enlarges the region around the node with the highest betweenness, showing these discontinuities in greater detail and contrasting them with the continuous color transitions produced by interpolation.

\begin{figure*}[hbtp]
\centering
\includegraphics[width=0.85\textwidth]{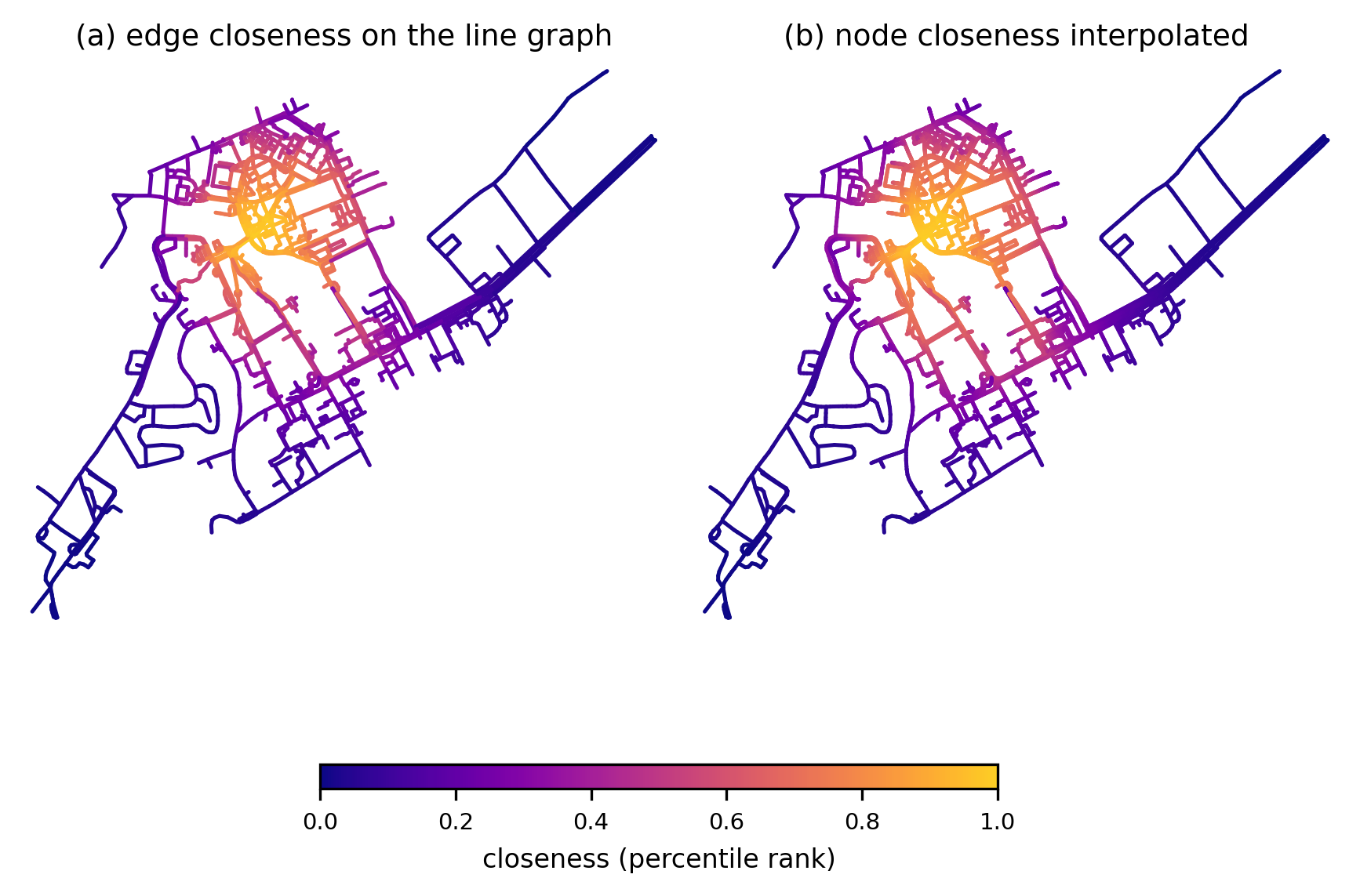}
\caption{Closeness centrality on the UPLB walking network. (a)~Edge closeness, computed as node closeness in the line graph of the original network. (b)~Node closeness, interpolated between endpoint nodes along each edge.}
\label{fig:close}
\end{figure*}

Figure~\ref{fig:close} presents the corresponding edge- and node-closeness maps. Unlike betweenness, closeness produces a relatively smooth spatial distribution in this network, and the flat edge representation exhibits smaller color discontinuities at intersections. The mean pairwise difference is only 7 color levels, compared with 62 levels for edge betweenness.

The node betweenness map uses interpolated values along the geographic geometry of each edge. Because the interpolation agrees with the corresponding node values at shared endpoints, the resulting interpolated field is continuous at network intersections. The same treatment was applied to node closeness. Unlike flat edge coloring, these representations show gradual color transitions along street segments rather than assigning a single color to each segment.

The interpolated maps should nevertheless be interpreted as visual representations of node-defined measures, not as independently computed centrality values at every point along a street. The colors between intersections are derived from the values at the two endpoints. Consequently, a high value at an intersection can influence the colors of its incident edges, including streets whose independently computed edge measures may be relatively low. The interpolation therefore improves visual continuity while introducing a representational assumption about how node values vary between intersections.

\subsection{Rendering Efficiency}

Table~\ref{tab:cost} compares the number of straight line pieces generated and the time required to construct their associated geometries and color values. Fixed-step subdivision of node betweenness at 1.5~m produced 35,385 line pieces and required 0.44~s. Adaptive subdivision reduced this to 21,686 pieces and 0.29~s, corresponding to approximately 39\% fewer pieces. For node closeness, adaptive subdivision generated 14,336 pieces and required 0.23~s.

\begin{table}[hbtp]
\centering
\caption{Number of straight line pieces and geometry/value construction time for each visualization method.}
\label{tab:cost}
\begin{tabular}{lrr}
\toprule
Visualization Method & Line Pieces & Construction Time~(s) \\
\midrule
Edge betweenness, flat & 3,377 & 0.02 \\
Node betweenness, fixed 1.5 m & 35,385 & 0.44 \\
Node betweenness, adaptive & 21,686 & 0.29 \\
Node closeness, adaptive & 14,336 & 0.23 \\
Walking time, linear, fixed 1.5 m & 35,385 & 0.45 \\
Walking time, exact, adaptive & 9,054 & 0.20 \\
\bottomrule
\end{tabular}
\end{table}

The edge betweenness map required only 3,377 pieces and 0.02~s because each edge retained a constant color along its geometry. This lower count reflects the simpler representation rather than a reduction in the computational cost of obtaining edge betweenness.

For walking time, the linear fixed-step representation generated 35,385 pieces and required 0.45~s, while the exact adaptive representation generated 9,054 pieces and required 0.20~s. This corresponds to approximately 74\% fewer pieces. However, this comparison combines two differences: the use of the exact within-edge profile and the use of adaptive rather than fixed-step subdivision. We therefore treat the reduction as a comparison of the two complete rendering treatments, rather than attributing the entire improvement to either difference independently.

\subsection{Within-Edge Walking-Time Profiles}

\begin{figure*}[hbtp]
\centering
\includegraphics[width=0.85\textwidth]{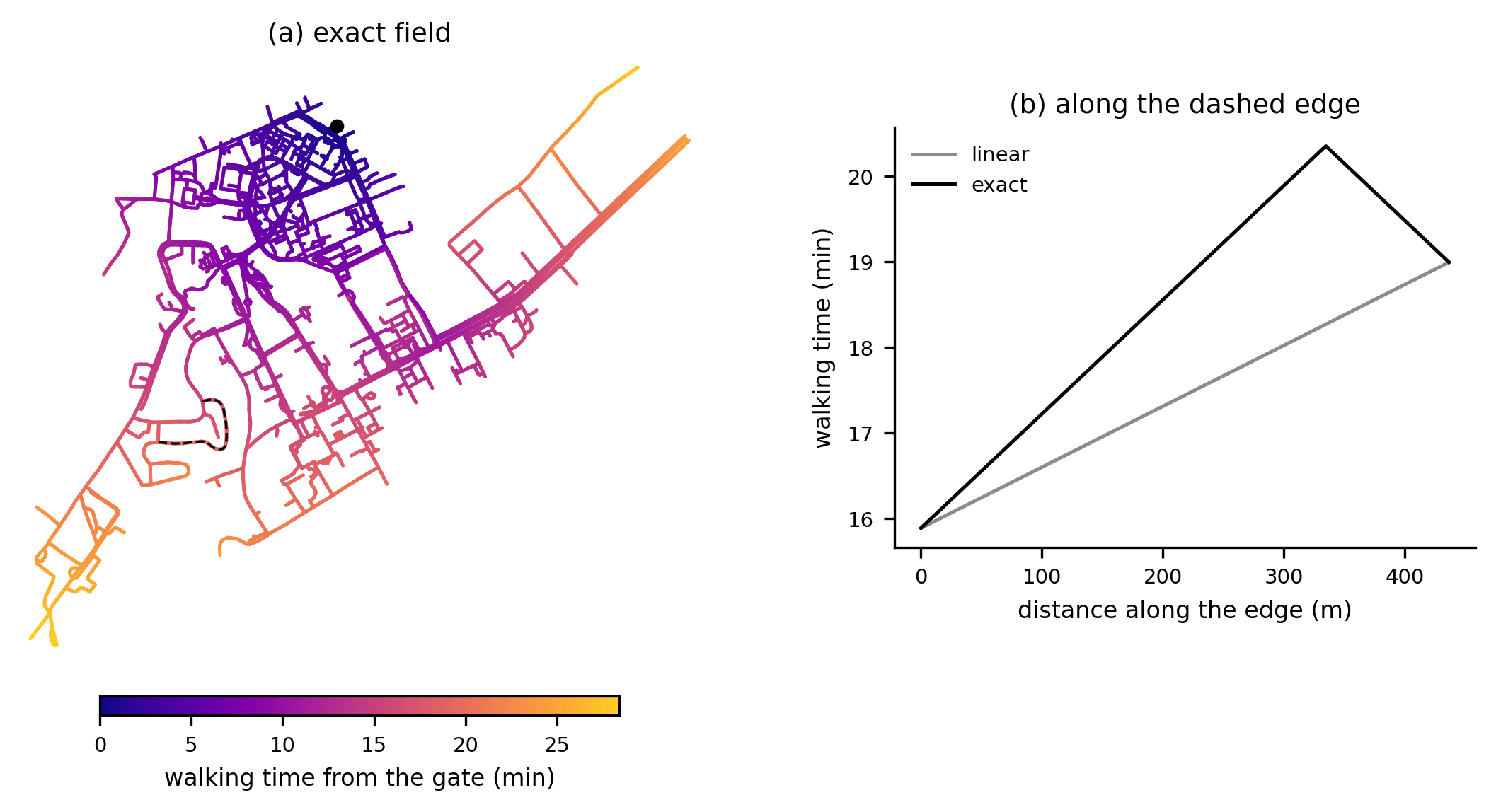}
\caption{Walking-time field from the UPLB main gate (black dot), assuming a constant walking speed of 4.5~km/h. (a)~Exact shortest-path walking time along the network, including interior points of edges. The black dashed edge is the focus of~(b). (b)~Walking-time profiles along the indicated black dashed edge, comparing the exact piecewise-linear profile with linear interpolation between endpoint travel times.}
\label{fig:time}
\end{figure*}

Figure~\ref{fig:time}(a) shows the exact walking-time field from the UPLB main gate, with travel time represented continuously along the network. Figure 4(b) compares the exact and linearly interpolated travel-time profiles along a representative edge. The latter illustrates how linear interpolation can underestimate the travel time at interior locations when the exact profile has an interior maximum.

The walking-time field differs from the centrality representations because travel time is defined not only at network intersections but also at arbitrary positions along an edge. Under the undirected, constant-speed model, the time required to reach a point along an edge is the minimum of the travel times through either endpoint. This produces a piecewise-linear profile that may attain its maximum within the edge rather than at an endpoint.

For the main-gate origin, 455 of the 1,468 edges satisfied the strict condition for an interior walking-time maximum. This count equals $m-n+1=455$, the cycle rank of the connected network. The correspondence is an observed result for this network and origin; it is not used as a general criterion for identifying edges with interior maxima. The actual criterion is the strict inequality involving the endpoint travel-time difference and the edge traversal time.

We compared the exact profile with straight-line interpolation between endpoint travel times. On the 455 edges with interior maxima, straight-line interpolation underestimated the travel time at interior locations. Sampling each profile at 101 equally spaced positions yielded an average worst-point discrepancy of approximately 0.14~min and a maximum of approximately 2.1~min. The largest discrepancy occurred along the 437~m Acacia loop, where the exact profile reaches an interior maximum that the straight-line interpolation does not capture (Figure~\ref{fig:time}(b)).

At the campus scale, the linear and exact walking-time maps appear broadly similar. However, the difference becomes more evident along long edges with interior maxima. In these cases, straight-line interpolation depicts travel time as increasing or decreasing directly between endpoint values, whereas the exact profile reflects the longer route required to reach interior locations from either endpoint. The Acacia loop illustrates how linear interpolation can consequently suggest that a walker reaches an interior location sooner than either available endpoint route permits.

The reported discrepancy values are sampled estimates based on 101 positions per edge. They should therefore be interpreted as numerical approximations of the worst-point differences rather than analytical maxima. The numerical results will also be finalized after ensuring that the edge lengths used in shortest-path computations and geometric profile calculations are consistent.

\section{Discussion}

\subsection{Matching Visualization Treatments to Network Attributes}

The results demonstrate that the visual representation of a network attribute should reflect where that attribute is defined. Edge-defined measures, node-defined measures, and quantities defined throughout the network geometry do not necessarily warrant the same rendering treatment.

For edge betweenness, assigning a constant color to each edge preserves the measure's graph-theoretic definition. Under the network model, a path traversing the interior of an edge must traverse that edge, since no intermediate graph node exists at which the path can turn. Thus, representing the edge's betweenness uniformly along its geometry is consistent with the underlying graph representation. It should not, however, be interpreted as a separately computed point-level pedestrian-flow measure.

Node-defined measures present a different visualization problem. Coloring only the intersections leaves the connecting street geometries without a continuous representation of the node values. Assigning each edge a single color would instead require an additional rule for selecting or combining its endpoint values. Interpolation provides one possible representation by extending the node values along the actual edge geometry. This treatment is useful when the purpose is to communicate how the values at adjacent intersections differ, but it does not change the underlying definition or computation of centrality.

Walking time presents a third case. Unlike centrality values defined on graph elements, the shortest travel time from an origin can be evaluated at arbitrary positions along an edge. Its within-edge variation follows from the network distances to the endpoints and the cost of traversing the corresponding portions of the edge. Consequently, a pointwise formulation is more appropriate than simply interpolating endpoint travel times.

These distinctions suggest that a network visualization should identify whether its colors represent edge values, interpolated node values, or quantities evaluated throughout the network geometry. The three treatments examined here are complementary rather than interchangeable.

\subsection{Visual Continuity and Analytical Interpretation}

Interpolating node values along edge geometries removes the color discontinuities that arise when adjacent edges are colored independently. At a shared node, the interpolated values on all incident edges agree with the node's value. The resulting representation is therefore continuous at intersections by construction.

This continuity is a property of the interpolation, not evidence that the interpolated values are analytically accurate at intermediate locations. In particular, interpolating node betweenness does not calculate the betweenness of arbitrary points along a street. It only provides a continuous visual transition between the values computed at the endpoints.

This distinction is important when interpreting streets adjacent to intersections with high centrality. Interpolation can extend the influence of a high-valued node into an incident edge even when the edge's own betweenness is relatively low. Such visual spillover may be useful for showing the spatial variation of node values, but it can also lead readers to interpret the colors as measurements of traffic or pedestrian movement along the entire street. The map legend and accompanying description should therefore state explicitly that the interpolated representation is derived from node values, as in the case in our figures here. 

The edge betweenness and interpolated node betweenness maps consequently answer different questions. The former shows the values associated with individual edges, while the latter communicates the variation between values at adjacent nodes. Neither representation should be treated as a substitute for the other.

\subsection{Efficiency and Limitations of Adaptive Subdivision}

The rendering comparisons show that adaptive subdivision can reduce the number of line pieces needed to represent interpolated values. By allocating more pieces to edges with greater endpoint variation and fewer pieces to edges with smaller variation, the method avoids subdividing every edge at the same fixed spatial interval. In the tested network, this reduced the number of pieces for node betweenness by approximately 39\% relative to fixed-step subdivision.

The reduction is useful because the number of individual line pieces contributes to the amount of geometry and color information that the plotting pipeline must construct. Nevertheless, the reported timings measure geometry and value construction, not necessarily the complete rendering cost. The results should therefore be understood as evidence of reduced construction work in the present implementation, rather than a general benchmark of graphics-rendering performance.

The adaptive rule is also a practical subdivision heuristic rather than a strict guarantee of perceptually uniform color changes. Its estimate of the required subdivision is based on endpoint variation in the normalized values. The subsequent interpolation and nonlinear percentile mapping mean that the actual color-index differences between rendered pieces need not be uniform. In addition, the length-based cap in the current implementation does not guarantee that every piece is at least the nominal 1.5~m interval.

Despite these qualifications, the results indicate that a variation-aware subdivision strategy can reduce the amount of geometry required for the tested representations. Further work could compare this approach with native vertex-color interpolation, GPU-based rendering, or other polyline-rendering techniques. Such comparisons would help establish whether explicit subdivision remains advantageous for larger networks or more demanding interactive applications.

\subsection{Implications of the Within-Edge Walking-Time Profile}

The walking-time results demonstrate a limitation of straight-line interpolation between endpoint travel times. When neither endpoint provides a shortest route to the other through the edge, the shortest travel time to an interior point is determined by the shorter of the two possible routes from the origin through either endpoint. As the point moves from one endpoint toward the other, the two candidate travel-time functions vary in opposite directions. Their minimum therefore forms a piecewise-linear profile with an interior maximum when the strict peak condition is satisfied.

This behavior explains why endpoint interpolation can underestimate the travel time at interior locations. A straight line between the endpoint travel times does not account for the additional distance that a walker must traverse from either endpoint to reach the interior point. The exact profile instead reflects the two possible routes and selects the shorter one at each position.

The Acacia loop (Figure~\ref{fig:time}) provides a concrete example of this difference. Its length makes the discrepancy between the linear and exact profiles particularly visible: the linear representation suggests a shorter travel time to an interior location than the network geometry and endpoint distances permit. The result is not merely a difference in color interpolation. It reflects a difference in the modeled travel-time field.

The formulation depends on several assumptions. It treats the network as undirected, assumes a constant walking speed, and assumes that traversal time is proportional to geometric edge length. It also assumes that an interior point can be reached through either endpoint, without additional access points or shortcuts along the edge. These assumptions are appropriate for the present model but limit the direct application of the formulation to other network settings.

In particular, directed networks require a direction-aware treatment of shortest-path distances and edge traversal. A strictly one-way edge does not have the same two-sided profile: travel along the edge is constrained by its permitted direction, and the interior maximum derived for the undirected case does not generally apply. Extensions to directed pedestrian networks must therefore account for the permitted movement directions and the corresponding endpoint distances.

\subsection{Limitations and Future Work}

This study evaluates the proposed rendering treatments on a single walkable campus network. Although the network provides a useful test case with a range of edge lengths and intersection configurations, the results do not establish that the same rendering costs or visual effects will hold for larger urban networks. Additional experiments on networks with different sizes, spatial structures, and connectivity patterns are needed to assess scalability and generality\footnote{Although we are confident that either given enough computing memory or leveraging distributed Python frameworks such as Dask~\cite{rocklin2015}, our Python computational pipeline will be able to scale and generalize as the size of the street network grows}.

The walking-time experiment also uses a single origin, the campus main gate. Since the location of the origin affects shortest-path distances and the occurrence and position of interior maxima, future experiments should examine multiple origins. Such experiments would help determine how consistently the observed behavior occurs across different parts of a network.

The use of percentile normalization introduces another limitation. It spreads skewed centrality distributions across the available color scale and makes relative differences easier to distinguish within a network. However, the resulting colors represent percentile positions rather than raw centrality magnitudes. Two networks with different centrality distributions may therefore assign similar colors to values that differ substantially in magnitude. Applications requiring comparisons across networks should consider retaining access to the raw values or providing an additional magnitude-preserving scale.

Finally, the present evaluation focuses on numerical and computational properties, including line-piece counts, construction times, and color-index discontinuities. It does not include a perceptual user study. We therefore do not claim that the proposed representations are universally more readable or that they improve users' analytical performance. A future evaluation could compare the treatments through controlled visualization tasks, examining whether readers can correctly distinguish edge-defined measures, interpret interpolated node values, and identify travel-time differences along long network segments.

Overall, the results support a quantity-aware approach to visualizing attributes along geographic networks. Flat coloring preserves edge-defined values, interpolation provides a continuous representation of node-defined values, and the pointwise shortest-time formulation represents within-edge walking-time variation under the stated assumptions. The contribution lies in integrating these treatments in a practical computational workflow and examining their numerical and rendering implications, rather than proposing new centrality measures or a general-purpose theory of network visualization.




\section{Conclusion}

We presented an integrated approach to visualizing centrality measures and walking-time distributions on spatial networks. The approach represents edge-defined centrality values uniformly along network segments, interpolates node-defined centrality values between segment endpoints, and uses adaptive geometric subdivision to construct continuous color transitions while limiting the number of rendered pieces. We also developed a within-edge walking-time representation based on shortest-path distances from a specified origin, accounting for the possibility that the shortest travel time to an interior point may be reached through either endpoint of its edge.

Our application to the University of the Philippines Los Ba\~nos road network demonstrated how these representations reveal different aspects of network structure and accessibility. The results showed that node-based interpolation provides continuous color transitions across intersections, whereas assigning a single value to each edge can produce visible discontinuities. Adaptive subdivision reduced the geometric workload required for the interpolated representations. The walking-time analysis further demonstrated that linear interpolation between endpoint travel times can underestimate travel times at interior locations, particularly on edges where the shortest-time profile has an interior maximum.

Taken together, these results demonstrate a practical visualization workflow for examining centrality and travel-time patterns in spatial networks. The approach complements conventional node- and edge-based network analysis by making variation along network segments explicit, while retaining the distinction between graph-derived measures and their visual interpolation.

\section*{A.I. Disclosure Statement}

Multiple modern A.I. chatbot systems were utilized in this academic work in the following editorial capacities:
\begin{enumerate}
\item \textbf{English Language Editor} – To critique and improve the clarity, grammar, readability, and comprehensibility of written compositions; cross-check the author's summaries and paraphrases of technical literature; and assist in evaluating the credibility of scholarly publications, including checks for predatory publishing practices, publication reputation, and retraction status.

\item \textbf{Mathematical Equation Editor} – To review the consistency and coherence of mathematical notation, variables, and symbols throughout the work, and to harmonize equivalent mathematical representations adopted from sources across different disciplines.

\item \textbf{Computer Program and Pseudocode Editor} – To examine the semantic and logical correspondence between mathematical expressions and their algorithmic implementations, and to improve the correctness, space-time efficiency, organization, and readability of computer programs and pseudocode.
\end{enumerate}

All A.I.-assisted suggestions and outputs were critically evaluated by the authors. The authors retain full responsibility for the accuracy, integrity, interpretations, and conclusions of this academic work.

\bibliographystyle{IEEEtran}
\bibliography{refs}

\end{document}